\pdfoutput=1
\documentclass[acmsmall,screen,nonacm]{acmart}
\acmJournal{TACO}
\setcopyright{none}
\usepackage{graphicx}
\usepackage{booktabs}
\usepackage{amsmath}
\usepackage{array}
\usepackage{tabularx}
\usepackage{multirow}
\usepackage{subcaption}
\usepackage{tikz}
\usetikzlibrary{positioning,calc}
\graphicspath{{figures/}}

\newcolumntype{Y}{>{\raggedright\arraybackslash}X}
\begin{document}
\title[Page Parcels for Lossless LLM Inference]{Page Parcels: Reducing Memory Storage and Traffic Requirements for Lossless LLM Inference}
\author{Maxwell Michalec}
\affiliation{%
  \institution{University of Wisconsin-Madison}
  \city{Madison}
  \state{Wisconsin}
  \country{USA}}
\email{michalec@cs.wisc.edu}

\author{Swamit Tannu}
\affiliation{%
  \institution{University of Wisconsin-Madison}
  \city{Madison}
  \state{Wisconsin}
  \country{USA}}
\email{swamit@cs.wisc.edu}

\author{Gurindar S. Sohi}
\affiliation{%
  \institution{University of Wisconsin-Madison}
  \city{Madison}
  \state{Wisconsin}
  \country{USA}}
\email{sohi@cs.wisc.edu}
\renewcommand{\shortauthors}{Michalec, Tannu, and Sohi}

\begin{abstract}
Large language model (LLM) inference places high demands on memory capacity and bandwidth through model weights and the key-value (KV) cache. We present Page Parcels, a memory-system organization that stores these data in a compact, bit-exact form and reconstructs native FP8 or BF16 values before computation. A fixed-width exponent code, an outlier stream, and unchanged sign and mantissa fields provide the evaluated lossless codec. The architectural contribution is the organization around that codec: independently decodable, variable-size chunks; chunk-vector indexing; packing of parcels across physical-frame boundaries; and shared metadata for offline-recoded weights and dynamically generated KV entries. Where Linearly Compressed Pages uses fixed-size compressed cache-line slots, Page Parcels uses independently decodable chunks of variable physical length and packs their parcels across frame boundaries. The design targets read-only weights and write-once KV chunks and requires operating-system and allocation support while retaining native inference arithmetic and kernels. Across four LLMs, checkpoint and captured-KV analysis yields net footprints of 70.9--71.2\% of native size for BF16 configurations and 84.4--88.2\% for mixed-precision configurations with FP8 weights and BF16 KV data. Two-layer DRAM replay reports 24.7--28.7\% lower BF16 traffic. Native-A100-calibrated roofline models project 1.26--1.40$\times$ decode speedup for three models, conditional on sufficient decoder throughput. These projections establish potential under the modeled conditions; they are not measurements of an integrated Page Parcels system.
\end{abstract}

\maketitle
\section{Introduction}

\begin{figure*}[t]
  \centering
  \includegraphics[width=\textwidth]
    {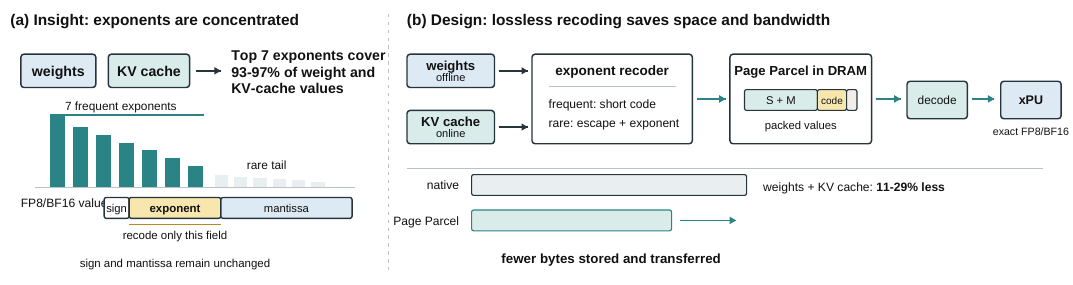}
  \caption{Page Parcels. \textbf{(a) Insight:} For BF16, seven exponents cover
  about 93--97\% of weight and KV-cache values. \textbf{(b) Design:} We
  recode weights and KV-cache values to reduce memory footprint and
  bandwidth, then decode them before computation.}
  \Description{Exponent distributions motivate recoding weights and KV values. The diagram follows data from the xPU through recoding, compact page parcels, and decoding back to native values.}
\label{fig:page-parcels}
\end{figure*}

Large language model (LLM) inference is already a major computing workload and is expected to grow significantly as LLMs are incorporated into more applications. Beyond today's frontier models running in large datacenters, we expect domain- and application-specific LLMs spanning a wide range of sizes and capabilities to proliferate across computing environments, from datacenters and cloud servers to enterprise systems, edge platforms, and personal devices. Processing hardware will be similarly diverse, including GPUs, TPUs, AI accelerators, and CPUs, or generically, \textit{xPUs}. In many of these environments, LLM inference will also execute alongside other applications and system software, sharing processing and memory resources.

Regardless of the environment, inference memory capacity, bandwidth, and traffic demands significantly affect performance, energy, and power consumption. These demands arise primarily from the LLM \textit{model weights} and the \textit{key-value (KV) cache}, which speeds up autoregressive inference by retaining intermediate results for reuse. Reducing these demands has therefore generated significant interest as a means of improving inference efficiency.

Reducing model-weight storage is a primary approach to lowering memory demands. One trend is toward progressively smaller floating-point representations: from 32 bits to 16 bits (BF16), 8 bits (FP8), and even 4 bits (FP4). Smaller representations also permit more arithmetic operations within the same silicon area. Many current models use BF16 and FP8 for most computation, while lower-precision representations such as FP4 introduce a different numerical contract. Quantization~\cite{awq,q-diffusion,qptq} similarly reduces weight size by mapping values to lower-precision representations, potentially sacrificing numerical fidelity and model accuracy~\cite{quantization-impact}. Thus, reducing memory demands while preserving the original numerical representation and values remains valuable.

Recent work has shown that the exponents of neural-network weights represented using 8-, 16-, or 32-bit floating-point formats are highly compressible~\cite{zipnn,neuzip,heilper2025lossless,dfloat11}. This observation has been used to develop software-level entropy-coded representations for storage~\cite{heilper2025lossless,zipnn}, networking~\cite{zipnn}, and GPU-kernel-based decompression~\cite{neuzip,dfloat11}. We use this established coding opportunity to develop a physical-memory organization for both static model weights and dynamically generated KV-cache entries. The organization keeps these data compact during inference while preserving the native floating-point values seen by computation.

Our proposal, depicted in Figure \ref{fig:page-parcels}, operates on floating-point weights and/or KV-cache entries within a virtual page. We observe that a few exponent values dominate: for FP8, 3 of 16 possible values account for 69--74\% of all exponents; for BF16, 7 of 256 account for 97\%. We exploit this property by recoding exponent bits within a virtual page, leaving sign and mantissa bits unchanged. Recoding is performed offline for weights and online for KV-cache entries. We use offline-profiled exponent mappings to simplify online KV recoding; profiling errors affect compressed size, while the explicit outlier representation preserves correctness. The resulting representation is packed into a \textit{Page Parcel}, smaller than the original virtual page, and stored compactly in physical memory until decoded as its data are delivered to the xPU.

Page Parcels retain native virtual addresses and reconstruct the original floating-point bit patterns through a dedicated recoded-data path. The proposed loading and allocation interfaces require runtime and operating-system support, while inference kernels continue to consume the original values. The evaluated access model consists of read-only weights and KV chunks that are written once and then streamed; general mutable-memory integration is outside the demonstrated scope.

Linearly Compressed Pages (LCP)~\cite{lcp} organizes each compressed page as fixed-size cache-line slots with separate storage for exceptional lines. Page Parcels changes both the access unit and the placement rule: independently decodable, multi-line chunks have variable physical lengths, a chunk vector identifies their boundaries, and consecutive page parcels can share and cross physical frames. Within a recoded chunk, an uncommon exponent adds only its original exponent bits to an outlier stream; the remaining values continue to use compact codes. Shared dictionaries and separate offline and online recoding paths apply this organization to weights and KV entries. These mechanisms address the spatially contiguous, read-mostly traffic of LLM inference by amortizing alignment and dictionary costs across chunks while preserving the virtual-page abstraction.

This paper makes three contributions:
\begin{itemize}
\item A chunk-oriented physical-memory organization combining a Page Parcel Table, Chunk Vector Table, and shared Recoding Dictionary Table to retain compact data through memory storage and transfers.
\item An FP8/BF16 instantiation using fixed-width exponent codes and explicit outliers, with offline weight recoding and profiled online KV recoding. We define the codec/layout boundary and identify which hardware and metadata remain specialized.
\item An evaluation separating exact representation-size accounting, two-layer DRAM replay, and native-execution-calibrated performance projections. Across four LLMs, net footprints are 70.9--71.2\% of native size for BF16 configurations and 84.4--88.2\% for mixed-precision configurations. Projected decode speedups of 1.26--1.40$\times$ for three models depend on decoder throughput and unmodeled integration costs.
\end{itemize}

Together, these results establish a concrete memory organization and its potential on the studied streams. The remaining implementation and comparative-validation requirements are stated in \S\ref{sec:eval-limits}.

\section{Motivating Data}

LLM inference operates on model \textit{weights} obtained during training and a \textit{key-value (KV) cache} generated dynamically during inference to accelerate subsequent-token processing. Both use floating-point formats that have trended toward fewer bits. Two widely used formats are BFloat16 and FP8\_E4M3, which we denote as BF16 and FP8, respectively. To motivate our proposal, we examine their memory requirements and value-distribution skew across several LLMs.

\subsection{Example LLMs}
\label{sec:ExampleLLMs}

We consider four publicly available LLMs: (i) Gemma-2-9B-it (Gemma2)~\cite{gemma2}, (ii) Meta-Llama-3.1-8B-it (Llama3.1)~\cite{llama3}, (iii) Qwen3-4B (Qwen3)~\cite{qwen3}, and (iv) coding-finetuned DeepSeek-Coder-V2-Lite-it (DSv2)~\cite{dsv2}. We evaluate each with all-BF16 weights and mixed-precision weights using FP8 for attention and multilayer perceptron (MLP) tensors and BF16 for normalization, token embedding, and language-model head tensors. All configurations use BF16 KV-cache values.

\subsection{LLM Memory Requirements}
\label{sec:MemRequire}

LLM inference consists of two phases: \emph{prefill}, which processes prompt tokens in parallel to generate the first output token, and \emph{decode}, which generates subsequent tokens autoregressively. Prefill has high arithmetic intensity and is typically compute-bound: model weights are fetched once and reused across prompt tokens, each of which generates a KV-cache entry. In contrast, decode has low arithmetic intensity and is typically memory-bound: generating each token requires fetching the model weights and the existing KV cache. Since each generated token extends the KV cache, the memory traffic per token grows with context length.

Table~\ref{tab:inference_memory_kv_cache} shows the memory required for the weights and KV cache of several LLMs at context lengths of 2K and 32K tokens and batch size 1. At 2K tokens, for the first three models, which use grouped-query attention, the KV cache is approximately 2--4\% the size of the model weights. At a 32K-token context length it accounts for over 20\% of total memory capacity. The capacity overhead is lower for DSv2, whose multi-head latent attention stores only a low-rank vector per token per layer in the KV cache. However, because DSv2 is a mixture-of-experts model and accesses only a fraction of its weights per model pass (4.8\,GB), the KV cache accounts for 17.5\% of decode memory traffic at 32K context length. At larger batches, such as batch 8, this fraction exceeds 50\%. Thus, as context length and batch size grow, the KV cache imposes substantial memory capacity and traffic demands, exacerbating the memory-bound behavior of decode.

\begin{table}[b]
\caption{Inference memory capacity requirements of BF16 models' weights and BF16 KV cache across context lengths (1\,GB $=10^9$ bytes)}
\label{tab:inference_memory_kv_cache}
    \centering
    \small
    \begin{tabular}{lc|cc}
        \toprule
        \multirow{2}{*}{\textbf{Model}} &
        \multirow{2}{*}{\textbf{Weights (GB)}} &
        \multicolumn{2}{c}{\textbf{KV Cache (GB)}} \\
        & &
        \textbf{2k Context} & \textbf{32k Context} \\
        \midrule\midrule
        Gemma2   & 18.5 & 0.70 & 6.34 \\
        Llama3.1 & 16.1 & 0.27 & 4.29 \\
        Qwen3    & 8.0  & 0.30 & 4.83 \\
        DSv2     & 31.4 & 0.06 & 1.02 \\
        \bottomrule
    \end{tabular}

\end{table}

\subsection{Value Distributions in LLMs}
\label{sec:ValDist}
We analyze the distributions of the values of weights and KV cache entries similar to~\cite{zipnn,dfloat11,neuzip,zipserv}, and observe a significant amount of repetition in the exponent values.

\begin{table}[t]
\caption{Select data for model weight values. Mixed-precision models' MLP weights are FP8. MDR is model-wide.}
\label{tab:weight_data}
    \centering
    \small
    \setlength{\tabcolsep}{2pt}       %
    \renewcommand{\arraystretch}{1.1} %
    \begin{tabular}{lc|c|cccc}
        \toprule
        \multirow{2}{*}{\textbf{Model}} &
        \textbf{Avg. Entropy} & \multirow{2}{*}{\textbf{MDR}} &
        \multicolumn{4}{c}{\textbf{Exponent Distribution (\%)}} \\
        & \textbf{of MLP} & &
        \textbf{Top-1} & \textbf{Top-2} & \textbf{Top-3} & \textbf{Top-7} \\
        \midrule\midrule
        \textit{Mixed-precision} & & & & & & \\
        Gemma2     & 6.498 & 78.5 & 30.3 & 55.5 & 73.1 & 99.2 \\
        Llama3.1   & 6.498 & 77.6 & 30.0 & 55.3 & 73.3 & 99.3 \\
        Qwen3      & 6.603 & 77.4 & 28.8 & 51.9 & 69.2 & 96.9 \\
        DSv2       & 6.482 & 80.2 & 30.8 & 56.0 & 73.8 & 99.4 \\
        \midrule\midrule
        \textit{BF16 Format} & & & & & & \\
        Gemma2     & 10.492 & 65.5 & 30.9 & 55.5 & 72.1 & 97.4 \\
        Llama3.1   & 10.409 & 65.0 & 30.8 & 54.4 & 72.9 & 97.2 \\
        Qwen3      & 10.557 & 65.9 & 30.0 & 53.4 & 70.0 & 96.6 \\
        DSv2       & 10.475 & 65.5 & 31.7 & 54.6 & 73.3 & 97.2 \\
        \bottomrule
    \end{tabular}

\end{table}

Table~\ref{tab:weight_data} characterizes weight distributions for the eight LLM configurations, with mixed precision above and BF16 below. The first column reports average Shannon entropy of the multilayer perceptron projection tensors, suggesting that FP8 and BF16 weights can theoretically be represented using about 6.5 and 10.5 bits per value, respectively. The second column reports model-wide \textit{memory demand reduction (MDR)}, normalized to 100 for the original representation. Here MDR denotes the remaining normalized memory demand, so a smaller value indicates a larger reduction. The entropy-based MDR is a zero-order reference for independent-symbol coding at each tensor's entropy in bits per value, excluding dictionary and alignment overhead. Similar entropy characteristics are observed across layers of each LLM.

\begin{table}[b]
\caption{Llama3.1 entropy of weight components}
\label{tab:component_entropy}
    \centering
    \small
    \setlength{\tabcolsep}{2pt}       %
    \renewcommand{\arraystretch}{1.1} %
    \begin{tabular}{l|ccc}
        \toprule
        \textbf{Variant} & \textbf{Sign} & \textbf{Exponent} & \textbf{Mantissa} \\
        \midrule
        BF16 & 0.999 & 2.583 & 6.912 \\
        Mixed: BF16 weights & 0.999 & 2.589 & 6.877 \\
        Mixed: FP8 weights & 0.999 & 2.582 & 2.978 \\
        \bottomrule
    \end{tabular}

\end{table}

\begin{table}[t!]
\caption{Select data for BF16 model key and value vectors generated using LongBench MultiNews task.\\
    $^a$Decoupled positional keys. $^b$Low-rank KV latent vector.}
\label{tab:kv_data}
    \centering
    \small
    \setlength{\tabcolsep}{2pt}       %
    \renewcommand{\arraystretch}{1.1} %
    \begin{tabular}{lcc|cccc}
        \toprule
        \multirow{2}{*}{\textbf{Model}} &
        \textbf{Avg.} & \multirow{2}{*}{\textbf{MDR}} &
        \multicolumn{4}{c}{\textbf{Exponent Distribution (\%)}} \\
        & \textbf{Entropy} & &
        \textbf{Top-1} & \textbf{Top-2} & \textbf{Top-3} & \textbf{Top-7} \\
        \midrule\midrule
        \textit{Keys} & & & & & & \\
        Gemma2     & 10.555 & 66.0 & 27.3 & 50.7 & 69.2 & 95.7 \\
        Llama3.1   & 10.598 & 66.2 & 28.2 & 50.8 & 68.2 & 95.6 \\
        Qwen3      & 10.776 & 67.4 & 25.0 & 48.0 & 63.1 & 93.4 \\
        DSv2$^a$   & 10.776 & 67.4 & 26.2 & 47.8 & 65.0 & 93.9 \\
        \midrule\midrule
        \textit{Values} & & & & & & \\
        Gemma2     & 10.565 & 66.0 & 29.8 & 53.7 & 71.2 & 96.6 \\
        Llama3.1   & 10.597 & 66.2 & 28.9 & 52.9 & 70.9 & 96.5 \\
        Qwen3      & 10.597 & 66.2 & 28.6 & 52.9 & 70.6 & 96.6 \\
        DSv2$^b$   & 10.577 & 66.1 & 28.7 & 53.5 & 71.0 & 96.8 \\
        \bottomrule
    \end{tabular}

\end{table}

FP8 and BF16 use 4- and 8-bit exponents, respectively, allowing 16 and 256 possible values. However, the four right columns of Table~\ref{tab:weight_data} show highly skewed exponent distributions. Top-1 reports the fraction of model weights with the most frequent exponent in each tensor, about 30\%. Top-2, Top-3, and Top-7 similarly report the fractions for the 2, 3, and 7 most frequent exponents. The top three account for about 70\% of the weights. The top seven cover 96.9--99.4\% in the mixed-precision configurations and 96.6--97.4\% in the BF16 configurations. The evaluated FP8 codec uses only the top three, leaving about 26--31\% of exponents as outliers.

As floating-point formats have distinct sign, exponent, and mantissa fields, Table~\ref{tab:component_entropy} reports the average entropy of each for BF16 and FP8 Llama3.1 weights. The low overall weight entropy stems primarily from the highly skewed exponent distribution. For BF16 and FP8, exponent entropy is 5.4 and 1.4 bits below the respective field widths. In contrast, sign entropy is 0.999, while mantissa entropy is only 0.1 bits below the field width for both formats. Thus, the sign and mantissa offer little opportunity for compression; most potential savings arise from the exponent.

Table~\ref{tab:kv_data} characterizes key and value vector distributions generated by the BF16 model variants for the LongBench~\cite{bai2024longbench} MultiNews benchmark. Like the weights, KV-cache values exhibit low entropy and theoretical compressibility, driven largely by skewed exponent distributions. This holds even for DSv2, which uses multi-head latent attention and stores a decoupled positional key and low-rank latent vector per entry. For the evaluated prompts, the exponent distributions, including the top exponents for each model, are stable \emph{across prompt and decode tokens for a given prompt} and \emph{across different prompts} (\S\ref{sec:eval-footprint}).

\subsection{The Takeaways}
\label{sec:takeaway}

The key takeaways are: \textit{(i) exponent recoding offers the primary opportunity for reducing memory footprint and traffic, while sign and mantissa offer little; and (ii) KV-cache memory demands become increasingly important with context length and can exceed those of the model weights.}

\section{Page-Level Number Storage}

The LLM's virtual address space contains model weights and KV-cache entries in their native floating-point formats. We collectively \textit{recode} values within each virtual page into a compact representation called a \textit{Page Parcel}, or simply a \textit{Parcel}. Only the parcel and metadata needed to reconstruct the data are stored in physical memory. On access, they are read to reconstruct the requested chunks, preserving the original bit patterns and native virtual addresses for the access model described below.

\subsection{Architectural Differences from LCP}
\label{sec:design-scope}

Page Parcels separate the codec from the organization that locates and transfers its output. The codec exploits the exponent skew characterized in \S\ref{sec:ValDist}; the memory organization preserves the resulting byte savings through chunk placement, metadata sharing, and physical-frame allocation. LCP~\cite{lcp} uses a common compressed cache-line size within each page, enabling direct calculation of a regular line's slot, with full-line exceptions stored separately. Page Parcels uses three different mechanisms to support streaming LLM data.

\textbf{Variable-size chunks and field-level outliers.} Each independently decodable chunk spans multiple native cache lines and occupies the number of physical lines required by its own recoded contents. Frequent exponents use fixed-width codes, while uncommon exponents retain their original bits in the chunk's outlier stream. Thus, an exponent outlier adds a field to the recoded representation, whereas an LCP line that exceeds its target slot size is stored as a full-line exception. A Page Parcels chunk uses native storage when recoding cannot save a line. This combines fine-grained handling of uncommon values with a bounded fallback unit.

\textbf{Chunk-vector addressing.} The Chunk Vector records boundaries for variable-length chunk parcels. Together with the Page Parcel Table, it locates a requested chunk without decoding preceding chunks and supports parallel reconstruction. LCP derives regular line positions from a fixed stride; Page Parcels derives chunk positions from explicit boundaries, allowing chunks within the same page to achieve different compressed sizes.

\textbf{Cross-frame packing and streaming operation.} Parcels start at cache-line boundaries and may span two physical frames, so adjacent virtual pages can share the remaining space in a frame. The RDT shares exponent dictionaries across pages, and static weight recoding and dynamic KV recoding feed the same parcel organization. These choices exploit immutable weights and write-once KV chunks. Chunk reconstruction amortizes metadata and alignment over contiguous accesses; isolated loads can incur additional fetching and decoding at chunk granularity.

\begin{figure*}[t]
  \centering

  \subcaptionbox{\label{fig:recoding_example}}[0.55\textwidth]{%
    \centering
    \includegraphics[width=\linewidth]
      {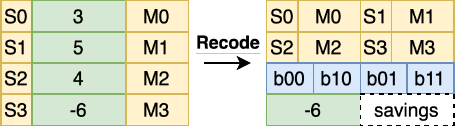}
  }
  \hfill
  \subcaptionbox{\label{fig:chunk_data_layout}}[0.40\textwidth]{%
    \centering
    \includegraphics[width=0.85\linewidth]
      {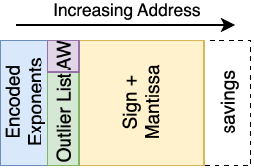}
  }

  \vspace{1em}

  \subcaptionbox{\label{fig:parcel_layout}}[0.90\textwidth]{%
    \centering
    \includegraphics[width=\linewidth]
      {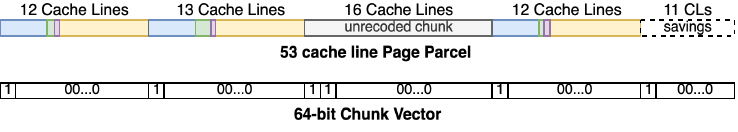}
  }

  \caption{
  \textbf{(a)} Schematic floating-point number recoding. S$n$ and M$n$ are the
  sign and mantissas of number $N$. The top exponents are 3, 4, and 5.
  \textbf{(b)} Chunk data layout. AW = alignment waste.
  \textbf{(c)} Page parcel layout and chunk vector. Recoded from 4\,KB
  page with $M=16$ lines, each 64\,B. Colors of regions correspond with (b).
  }
  \Description{A schematic exponent-recoding example, the encoded-exponent, outlier, and sign-mantissa streams, and a 64-line page packed into 53 lines with a chunk vector.}
\label{fig:parcel_representation}
\end{figure*}

\subsection{Floating-point Number Recoding Scheme}
\label{sec:expenc}

Since the sign and mantissa offer little opportunity for compression, we leave them unchanged and recode only the exponent. Let $N_{\text{exp}}$ denote the original exponent width ($N_{\text{exp}}{=}4$ for FP8 and 8 for BF16). For each page, we construct an exponent histogram and select an encoded width $N_{\text{enc}} < N_{\text{exp}}$. The $2^{N_{\text{enc}}}-1$ most frequent exponents are assigned distinct codes; the rest use a single outlier code and retain their original exponents. Specifically: (1) \textbf{FP8:} With $N_{\text{enc}}{=}2$, the three most frequent exponents map to \texttt{00}, \texttt{01}, and \texttt{10}, while \texttt{11} identifies outliers. (2) \textbf{BF16:} With $N_{\text{enc}}{=}3$, the seven most frequent exponents map to \texttt{000}--\texttt{110}, while \texttt{111} identifies outliers. Original outlier exponents are stored, in order, in an \textit{outlier list}. Figure~\ref{fig:recoding_example} illustrates this recoding.

As shown in Table~\ref{tab:weight_data}, 70\% of FP8 weight exponents are Top-3 and require 2 bits, while the remaining 30\% require 6 bits (2-bit outlier code plus 4-bit exponent), averaging 3.2 bits versus 4 originally. For BF16, 97\% are Top-7 and require 3 bits, while the remaining 3\% require 11 bits (3+8), averaging 3.24 bits versus 8 originally. Including the unchanged sign and mantissa, the representation averages 7.2 versus 8 bits per FP8 value and 11.24 versus 16 bits per BF16 value. Similar reductions apply to KV-cache values.

\subsection{Chunks Within a Virtual Page}

A \textit{virtual page} is a \textit{fixed-size, contiguous region of virtual memory}. To enable parallel recoding and decoding and efficiently support larger pages, we divide it into fixed-size \textit{chunks}, which can be recoded and decoded independently. A cache line---the unit of transfer through a memory hierarchy---is a natural minimum chunk size. More generally, we use chunks of $M$ cache lines, where $M$ is a power of two.

\subsection{Chunk and Page Parcel Data Layout}
\label{sec:ParcelDataLayout}

The bits of the numbers in a virtual-page chunk are stored in a recoded \textit{chunk parcel} as follows (Figure~\ref{fig:chunk_data_layout}): (i) the stream of recoded exponent codes, (ii) the ordered outlier list containing the full original exponent bits for values with outlier exponents, in order of occurrence, and (iii) the array of sign+mantissa bits. This ordering places the recoded exponents before the unchanged sign+mantissa bits, allowing a decoder to begin reconstructing exponents before accessing the sign+mantissa bits and thus start decoding earlier.

For example, a chunk parcel for a 1\,KB chunk containing 512 BF16 values has $3\times512$ bits, or 192 bytes, of exponent codes, followed by $X$ bytes for the outlier list, for $X$ outlier exponents, and then 512 bytes of sign+mantissa bits.
For 64\,B lines, its aligned storage requirement is therefore
\begin{equation}
 B_{\mathrm{chunk}}(X)=64\left\lceil\frac{704+X}{64}\right\rceil\ \text{bytes},
 \label{eq:chunk-space}
\end{equation}
before applying the unrecoded fallback. As an analytical illustration, $X=16$ yields 720 payload bytes and 768 aligned bytes, saving four lines relative to the 1024-byte input. This is a calculation from the layout, not an additional measured compression result. The one-line-saving rule admits recoding for $X\leq256$ in this example; larger outlier lists fall back to the original chunk. 

Recoding is performed only if at least one cache line is saved; otherwise, the original chunk is stored as is. Chunk parcels are cache-line aligned to allow their physical-memory locations to be easily identified, as described below. This results in some unused space, which we call \textit{alignment waste}, when the outlier list does not fully occupy its last cache line.

The chunk parcels of a virtual page are concatenated to form a \textit{page parcel}, a variable-size physical-memory region no larger than the original page. Figure~\ref{fig:parcel_layout} shows an example for a 64-line virtual page divided into four 16-line chunks. The first, second, and fourth chunks are recoded into 12, 13, and 12 lines, respectively, while the third is not recoded and remains unchanged at 16 lines. The resulting page parcel occupies 53 lines, saving 11. The bottom of the figure shows its chunk vector, described in \S\ref{sec:ChunkTable}.

Each chunk could use an independent exponent recoding dictionary. However, empirically, we find that exponent distributions across chunks of a virtual page are sufficiently similar that a single dictionary works well, avoiding the overhead of largely redundant per-chunk dictionaries.

The metadata describing a page parcel's recoding and layout includes the data type, the recoding dictionary, and per-chunk location and recoding information. These are separate structures: an 8-byte PPT entry replaces the conventional last-level page-table entry, a 4\,KB virtual page requires an 8-byte chunk vector, and a BF16 dictionary requires seven bytes shared by all pages using that mapping. The data-type bit and dictionary index reside in the PPT entry. Thus, the dictionary is not replicated in every page's chunk vector. We describe these structures and their accounting below.

We next describe how the metadata and page parcel for a virtual page are stored, followed in \S\ref{sec:Decoder} by how decoders use them to reconstruct the original virtual page.

\begin{figure}[t]
    \centering
    \includegraphics[width=0.75\linewidth]{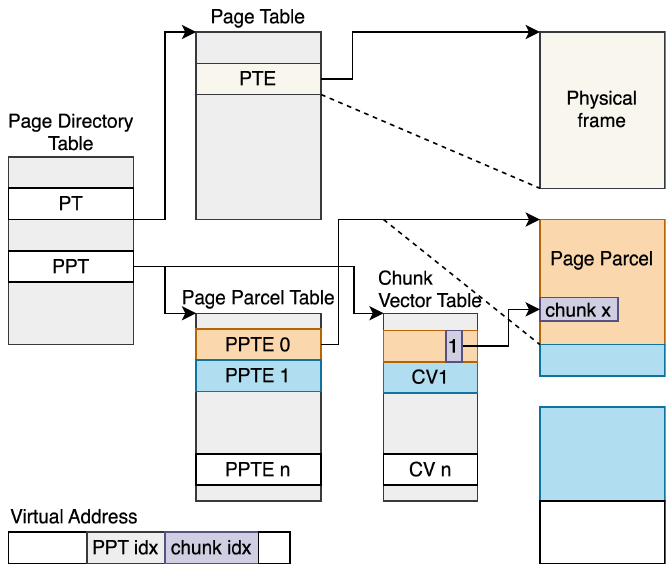}
    \caption{Page parcel and chunk mapping in PT hierarchy}
    \Description{A page-table hierarchy routes virtual pages through PPT entries and chunk vectors to page parcels packed in physical frames.}
\label{fig:ppt_cvt_pt}
\end{figure}

\section{Virtual-Physical Memory with Parcels}
\label{sec:epa}

The conventional virtual-memory abstraction consists of fixed-size virtual pages, physical page frames, and page-table mappings from virtual pages to physical frames. A \textit{physical frame} is a \textit{fixed-size, contiguous region of physical memory} allocated and managed by the OS. We extend this abstraction to support compact, variable-size \textit{page parcels}.

Conventionally, a virtual page maps to an aligned physical frame of the same size. In our abstraction, a page parcel can begin at any cache-line-aligned address within a physical frame. Thus, multiple page parcels may share a physical frame, and a page parcel may span frame boundaries. As conventionally, physical-frame and virtual-page sizes are equal; because a page parcel is no larger than its virtual page, it can occupy at most two physical frames.

\subsection{Page Parcel Table (PPT)}
\label{sec:ppt}

We use a \textit{Page Parcel Table (PPT)} to map a virtual page to its physical-memory parcel.  It takes the place of a last-level page table, as illustrated in Figure~\ref{fig:ppt_cvt_pt}.

\begin{figure}
    \centering
    \includegraphics[width=0.65\linewidth]{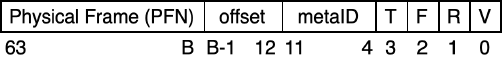}
    \caption{Page Parcel Table Entry fields. $B$ is the \texttt{PFN}'s starting index, determined by virtual page size.}
    \Description{The 64-bit entry has physical frame number, offset, metadata index, data type, multi-frame, recoded, and valid fields.}
\label{fig:ppt_entry}
\end{figure}

Figure~\ref{fig:ppt_entry} depicts a PPT entry (PPTE) and its fields. From the least significant bit, each PPTE contains valid (\texttt{V}) and recoded (\texttt{R}) bits, indicating whether the page is allocated and may contain recoded chunks, respectively. The multi-frame bit \texttt{F} indicates whether the page parcel spans two physical frames, while \texttt{T} identifies the page's original data type. Our design uses one bit to distinguish BF16 from FP8, but can be expanded to support additional types. The 8-bit \texttt{metaID} indexes the Recoding Dictionary Table (\S\ref{sec:RecodingDictTable}), which contains the page's recoding dictionary. The remaining bits specify the parcel's cache-line \texttt{offset} within its starting physical frame and the \texttt{PFN} of the physical frame in which it ends.

The sizes of the \texttt{offset} and \texttt{PFN} fields depend on the virtual page size. We denote PPTE bit index $B$ as the first \texttt{PFN} bit, with \texttt{offset} ending at $B-1$. For a 4\,KB page and 64\,B cache lines, \texttt{offset} requires 6 bits, yielding $B=18$ and a 46-bit \texttt{PFN}. Each doubling of the page size increments $B$, adding one \texttt{offset} bit and removing one \texttt{PFN} bit.

When a parcel spans two physical frames (\texttt{F=1}), the requested and preceding PPTEs are needed to locate and fetch all its lines. Because parcels are packed contiguously, the requested parcel begins immediately after the preceding one. Thus, the preceding PPTE identifies the frame containing its first line, while the requested PPTE provides the remaining information to locate and decode the parcel.

For applications that stream through virtual pages, as is common in LLM inference, the preceding PPTE was likely recently accessed; a PPTE cache can reuse this metadata; its miss rate and access latency require evaluation. Further, for data recoded offline with parcel sizes known in advance (\S\ref{sec:StaticRecoding}), physical frames can be allocated consecutively. For a parcel spanning two frames, its first frame is then simply $\texttt{PFN}-1$, allowing a single PPTE to locate and fetch the entire parcel.

\subsection{Recoding Dictionary Table (RDT)}
\label{sec:RecodingDictTable}

Metadata may be unique to each page, shared across recoded representations, or both. We share recoding parameters across pages and chunks, while each page maintains its own parcel-layout information. Shared parameters are stored in a \textit{Recoding Dictionary Table (RDT)}, indexed by the PPTE's \texttt{metaID}. Each RDT entry maps recoded exponent codes to original exponents. The RDT may reside in memory or, if sufficiently small, on chip. A page parcel's layout and extent are specified by its chunk vector, described next.

\begin{figure*}[t]
    \centering
    \includegraphics[width=0.90\linewidth]{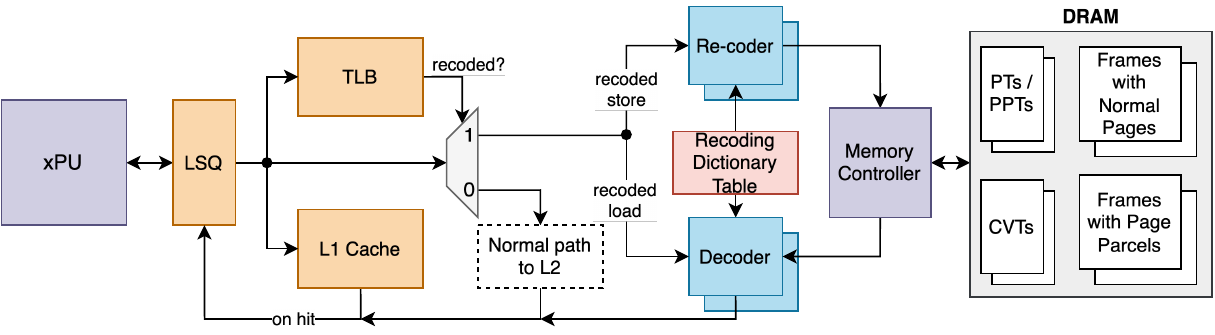}
    \caption{Memory subsystem extended with recoded data path}
    \Description{Conventional requests use the cache hierarchy; recoded requests use parallel recoders and decoders between the xPU and memory controller, with shared metadata.}
\label{fig:top_mem}
\end{figure*}

\subsection{Chunk Vector Table (CVT)}
\label{sec:ChunkTable}

To enable parallel recoding and decoding, chunk boundaries must be identified. During recoding, they are implicit because virtual-memory chunks have fixed size. During decoding, however, recoded chunks are variable-sized, so their starting locations within a page parcel must be identified. Further, chunks retained in their original representation, e.g., due to too many outlier exponents, must be distinguished from recoded chunks. We track both using a \textit{Chunk Vector (CV)}. Recoded chunks occupy an integer number of cache lines and are cache-line aligned. For a virtual page of $S$ cache lines, also the maximum page-parcel size, the CV is an $S$-bit vector identifying each chunk's starting cache line.

A \texttt{1} in the CV marks the start of a chunk. For a recoded chunk, the following bit is \texttt{0}; for an unrecoded chunk, it is \texttt{1}, producing \texttt{11}. This encoding is unambiguous if recoded chunks occupy at least two cache lines, since the line following a recoded chunk's start cannot start another chunk. Empirically, for original chunks larger than four cache lines (256 bytes), recoded chunks always satisfy this constraint; we therefore impose a minimum recoded size of two lines. An unrecoded chunk retains its fixed size of $M$ lines, while a recoded chunk ends at the start of the next chunk. A \texttt{1} after the last chunk marks its end. Because a page is recoded only if at least one chunk saves a line, its parcel occupies at most \(S-1\) lines, leaving one CV bit to mark the end.

For each virtual page with a PPT entry, we maintain a corresponding CV in a \textit{Chunk Vector Table (CVT)}, also indexed by VPN, as shown in Figure~\ref{fig:ppt_cvt_pt}. In the example of Figure~\ref{fig:parcel_layout}, the CV is shown below the page parcel, and its CVT entry would store \texttt{0x8008006000400400}, with the first line represented by the most significant bit.

\subsection{Interface Between Layout and Recoding}
\label{sec:codec-interface}

The PPT and CVT describe parcel location, chunk boundaries, and original versus recoded storage; they do not encode the arithmetic meaning of an exponent. At this boundary, a suitable lossless codec must accept a fixed-size input chunk, provide its encoded extent before placement, reconstruct that chunk independently using identified metadata, and retain the original bytes whenever line-aligned recoding fails to save a line. The CV representation additionally requires recoded chunks to occupy at least two lines. These conditions explain which parts of the organization can be reused beyond exponent recoding.

The implementation presented here remains specialized: the type bit selects BF16 or FP8, the RDT stores exponent mappings, and the recoder and decoder implement the corresponding bit layouts. Supporting another codec would require a codec selector or a revised type encoding, a definition of its metadata, and matching hardware; it is not enabled merely by retaining the PPT and CVT. We evaluate only exponent recoding. Thus, the contribution is a memory organization with an explicit codec boundary and an evaluated LLM-specific instantiation, rather than evidence that an arbitrary codec would meet the same compression or throughput targets.

\begin{figure}[t]
    \centering
    \subcaptionbox{Decoder.}[0.92\linewidth]{\includegraphics[width=\linewidth]{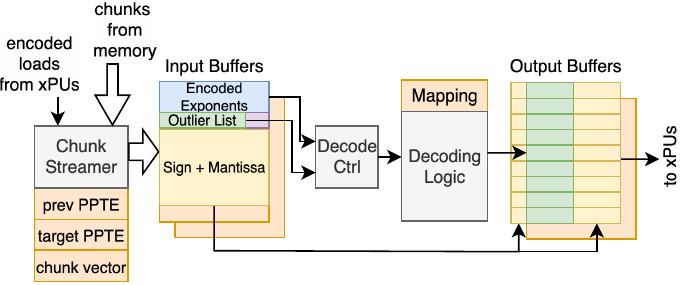}}
    \par\medskip
    \subcaptionbox{Recoder.}[0.92\linewidth]{\includegraphics[width=\linewidth]{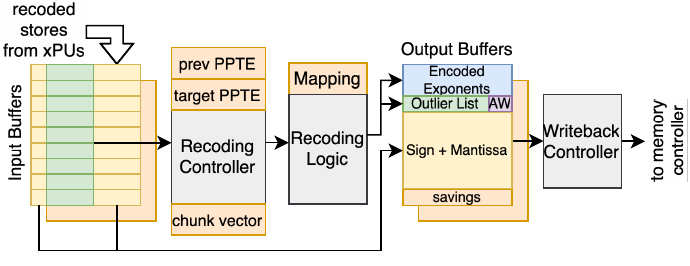}}
    \caption{Memory-path decoder and recoder with chunk buffers, mapping logic, and metadata state.}
    \Description{The decoder fetches parcel data into input buffers and reconstructs exponents using the dictionary and outlier list. The recoder accepts native values, applies exponent mappings, and sends recoded chunks and metadata to the writeback controller.}
    \label{fig:recoder-decoder}
\end{figure}

\subsection{Impact of Chunk and Page Sizes}

The chunk size $M$ is a key design parameter because chunks are independently recoded and decoded. Larger chunks reduce alignment waste but increase decoding latency and reduce within-page decode parallelism. In contrast, virtual page size $S$ has negligible impact on recoded data size: larger pages simply contain more chunks, with parcels packed consecutively in physical memory across frame boundaries. The representation can therefore describe standard 4\,KB pages, 64\,KB pages, and larger pages without changing the chunk codec; larger CVs and their lookup cost remain implementation considerations.

As with a conventional page table, larger virtual pages reduce the number of PPT entries mapping a given amount of memory. In contrast, total CVT size is independent of page size: each cache line of allocated virtual memory requires one CVT bit. Larger pages therefore yield fewer but proportionally larger CVs, leaving total CVT storage unchanged. We evaluate these overheads for various LLMs in \S\ref{sec:eval-footprint}.

\section{Static and Dynamic Recoding}
\label{sec:Recoding}

Although weights and KV-cache entries use the same recoding scheme, they become available at different times. LLM weights are fixed after training and shared across inference instances, whereas the KV-cache is generated during inference and unique to each instance. We therefore use \emph{static recoding} for weights, performed offline, and \emph{dynamic recoding} for KV-cache entries as they are generated.

\subsection{Static Recoding of Weights}
\label{sec:StaticRecoding}

For static recoding, we load the model weights and divide each virtual page into chunks of the target system's size $M$. For each page, we construct an exponent histogram, identify the most frequent exponents, and select the exponent mapping as described in \S\ref{sec:expenc}.

We identify distinct sets of selected exponents across pages and assign each a unique \texttt{metaID}. A consistent exponent ordering ensures that pages with the same set use the same mapping. We then recode each chunk, retaining its original representation if recoding saves less than one block, and generate the page metadata, including its \texttt{metaID} and chunk vector. Finally, the chunks and metadata are written to disk as the recoded model, which is then loaded for inference.

\subsection{Dynamic Recoding of KV-Cache}
\label{sec:DynamicRecoding}

Unlike model weights, KV-cache entries are generated during inference and must therefore be recoded online. Recoding requires an exponent mapping for each page. Rather than determine mappings dynamically, we obtain them through offline profiling and use a lightweight hardware recoder to apply them as KV-cache entries are generated.

Within the evaluated prompts, profiling shows similar key and value exponent distributions across vectors and prompts, with stable most-frequent exponents. Some layers have distinct distributions, but these too are stable across prompts. We exploit this stability by profiling KV-caches across prompts and selecting separate per-layer mappings for keys and values. Each unique mapping is assigned a \texttt{metaID}, allowing layers with the same mapping to share an RDT entry. Across the evaluated source--target prompt pairs, transferring a per-layer mapping changes value-stream MDR by at most 0.06 percentage points relative to profiling on the target prompt (\S\ref{sec:eval-footprint}). This comparison supports the profiling approach within the evaluated prompt set; it is not a comparison against an optimal per-chunk mapping. 

\section{Overall Memory System Operation}
\label{sec:MemoryOperation}

\subsection{Overview}

To transparently support recoded data, we extend the memory subsystem with a dedicated path between the xPU and memory controller, as shown in Figure~\ref{fig:top_mem}. During address translation, an access whose PPT entry has its recoded bit set (\texttt{R=1}) is directed to this path. All other accesses proceed through the conventional cache hierarchy.

The access model is an allocated stream whose chunks are completed once and then read without modification. We preserve native virtual addresses and exact returned values under this model. Arbitrary in-place overwrites, coherent writable aliases, partial-chunk publication, and migration or reclamation of individually packed parcels require additional protocols not evaluated here. In particular, predecessor-dependent translation for a parcel spanning frames constrains independent remapping, and the compressed-address fields shown in the PPTE do not specify a complete implementation of access permissions and other conventional PTE attributes.

The recoded-data path contains hardware recoders and decoders and an on-chip metadata table. Recoded data bypasses the conventional cache hierarchy, consistent with its streaming access pattern: each chunk is written once and subsequently read without modification. The metadata table stores the RDT, requiring at most 143 seven-byte entries in the evaluated configurations (\S\ref{sec:eval-footprint}) for an LLM's shared weight and KV-cache exponent mappings. Loads are sent to decoders, which fetch the parcel data and reconstruct the original values for the xPU. Stores are sent to recoders, which buffer and recode data at chunk granularity before writing the parcels to memory.

\subsection{Loading Statically Recoded Data}
\label{sec:LoadingStatic}

To load statically recoded weights (\S\ref{sec:StaticRecoding}), we introduce the \texttt{load\_recoded()} system call, which takes a file pointer to the recoded model. Before inference, the operating system uses the model's layout and metadata to allocate physical memory, load its parcels, initialize the corresponding PPT and CVT entries, and populate the on-chip RDT. Once initialized, hardware decoders reconstruct the original weights as they are accessed by the xPU, as described next.

\subsection{Parcel Decoding and Original Data Recreation}
\label{sec:Decoder}

When an xPU issues a load, its address is translated normally. If the translation yields a PPT entry with \texttt{R=1}, the load and PPT entry are forwarded to the recoded-data path for decoding, where a hardware decoder, shown in Figure~\ref{fig:recoder-decoder}, reconstructs the original data requested by the xPU. Because a page's chunks are recoded independently, multiple chunks can be decoded in parallel to match DRAM bandwidth and increase the effective bandwidth observed by the xPU. If a decoder is already decoding the target chunk or retains its decoded contents, the load is directed to it; otherwise, it is assigned to an available decoder.

Decoding needs the page parcel location, its chunk vector, and the exponent mapping used. The target PPTE identifies the page parcel's frame or, if \texttt{F=1}, indicates that the preceding PPTE is also required which the decoder obtains from a small cache of recent PPTEs or from memory. The page's chunk vector is obtained from the CVT and its exponent mapping from the on-chip RDT.

The PPT entry or entries determine the parcel's physical address range, while the chunk vector locates the target chunk and determines its extent. Parcel lines are fetched from DRAM and streamed for decoding by a chunk streamer. The decoder maps recoded exponent codes through the RDT, obtaining original exponents for outlier codes from the ordered outlier list. While decoding the exponents, the chunk streamer fetches the remaining parcel lines containing the unaltered signs and mantissas. These are forwarded directly to their original positions in the output buffer, reconstructing the chunk. The parcel layout permits overlapping exponent reconstruction with subsequent sign and mantissa fetches; achieved overlap depends on decoder throughput and buffering. Once decoding completes, the output buffer is marked valid and pending loads to the chunk are served from it.

\subsection{Dynamic Recoding for KV-Cache Entries}

The process of dynamically recoding a KV-cache entry's page(s) uses the associated layer's offline-profiled exponent mapping (\S\ref{sec:DynamicRecoding}) to create its page parcel and associated chunk vector. The page parcel is written to DRAM, the chunk vector to the CVT, and the associated PPTE is updated accordingly.

To facilitate this, we introduce two system calls: (i) \texttt{recode\_init()}, which installs the profiled mappings in the RDT at model load, and (ii) \texttt{malloc\_recoded()}, which allocates virtual memory that is recoded as it is later written. Each layer's key and value caches are allocated using \texttt{malloc\_recoded()}, which specifies (a) allocation size, \texttt{size}; (b) data type, \texttt{T}; and (c) the mapping's \texttt{metaID}, with the OS creating the corresponding PPT entries.

Figure~\ref{fig:recoder-decoder} illustrates the hardware recoder. The first store to a chunk is assigned to an available recoder, and subsequent stores are directed to it until the chunk is complete. The recoder fetches the page's chunk vector from the CVT and uses the PPTE's \texttt{metaID} to obtain its exponent mapping from the on-chip RDT.

The recoding logic applies the mapping to produce the layout described in \S\ref{sec:ParcelDataLayout} while tracking the outlier-list size. The unchanged signs and mantissas are forwarded directly to the recoder's output buffer. If recoding saves at least one cache line, the recoded chunk parcel is prepared for the writeback controller; otherwise, the original chunk is retained. If a page's chunks are produced sequentially, the CV will indicate the chunk parcel's position as immediately after its predecessor and the writeback controller will write it out. However, as multiple chunks can be recoded independently in parallel and to tolerate chunks in a page not being produced strictly in-order, then once the chunk parcels' sizes are known, the writeback controller determines their positions and writes them out to memory. Once the starting position of a chunk parcel is known, the recoder updates the CV with the next chunk's starting position, including the \texttt{11} pattern for an unrecoded chunk, and updates the CVT. Finally, after writing out the chunk parcel(s), the writeback controller updates the PPTE's \texttt{R}, \texttt{F}, and \texttt{PFN} fields as needed.

\subsection{Overhead of Hardware Decoder and Recoder}
\label{sec:HardwareOverhead}

To realize the full effective-bandwidth increase enabled by recoding, the hardware recoders and especially decoders must match DRAM bandwidth. Decoding requires only dictionary mappings and potential next-outlier lookups to reconstruct exponents, while recoding selects the appropriate codes and places outliers into a list. These functions can be implemented with simple muxes, without expensive CAMs. Decoding can be further parallelized within a chunk by adding markers that divide the outlier list into sections corresponding to groups of recoded exponents, allowing the groups to be decoded in parallel. Such markers would add storage and transfer overhead not included in the evaluated layout. Similarly, multiple values within a chunk can be recoded in parallel, with a prefix-sum operation determining outlier positions. Combined with the pipelining of \S\ref{sec:Decoder}, these techniques provide a path toward the required throughput. Chunk-sized SRAM buffers are an explicit storage cost; the area, timing, and energy of lookup, outlier indexing, steering, and buffering still require hardware implementation and synthesis.

For a target bandwidth of 51.2\,GB/s per 64-bit HBM3 channel, 500\,MHz recoders and decoders, and an MDR of 70 for BF16 values, each channel requires at least 74 decoded and 74 recoded exponents per cycle. This is a required throughput budget, not a measured hardware capability. Using 2--4 recoders and decoders per channel is a design target whose feasibility depends on their sustained per-cycle throughput, buffer capacity, and backpressure behavior; it has not been established by RTL synthesis or silicon measurements.

\section{Evaluation}
\label{sec:evaluation}

Our evaluation asks three questions:
\textbf{(1)} After profiled recoding, cache-line packing, and the specified metadata, how much physical memory do page parcels save? (\S\ref{sec:eval-footprint})
\textbf{(2)} Do the smaller parcels reduce DRAM traffic and service time without disrupting row locality? (\S\ref{sec:eval-dram})
\textbf{(3)} What decode-latency benefit is projected under an adequately provisioned memory-path codec? (\S\ref{sec:eval-performance})

The evidence has three distinct levels. Checkpoint weights and captured KV values establish the achievable representation size on the evaluated data. Memory-system replay tests how the corresponding access schedules interact with DRAM. Native GPU measurements calibrate a roofline projection of inference latency. Table~\ref{tab:evidence-scope} separates these levels because agreement at one level does not establish an implemented system's behavior at another. In particular, this evaluation does not measure end-to-end inference on a Page Parcels hardware prototype.

\begin{table}[t]
\caption{Evidence and the scope of the claims it supports.}
\label{tab:evidence-scope}
\centering
\small
\begin{tabularx}{\linewidth}{@{}>{\raggedright\arraybackslash}p{0.22\linewidth}YY@{}}
\toprule
Evidence & What is evaluated & What it establishes \\
\midrule
Data characterization & Checkpoint weights and captured KV values; exact encoded sizes and alignment & Lossless size reduction for the evaluated models and prompts \\
DRAM simulation & Two-layer schedules replayed in Ramulator~2.0 with HBM3 and DDR5 & Traffic, drain cycles, and row locality for those schedules \\
Energy estimate & Replayed bits and activations, with assumed energy coefficients & DRAM energy under the stated model; excludes the codec \\
Native GPU timing & Native vLLM latency and matched native/DFloat11 timing & Baseline calibration and measured software-decompression cost \\
Parcel latency projection & Calibrated roofline with reduced traffic & Conditional speedup, assuming adequate codec throughput and hidden overheads \\
\bottomrule
\end{tabularx}
\end{table}

\subsection{Page Parcels Preserve the Capacity Savings}
\label{sec:eval-footprint}

\begin{figure}[t]
    \centering
    \includegraphics[width=0.75\columnwidth]
        {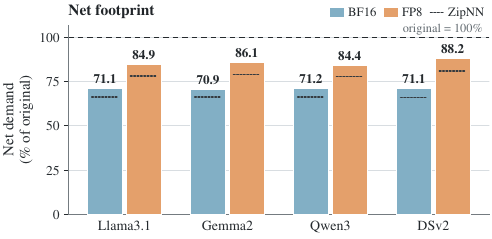}
    \caption{Calculated physical-memory demand for captured data after recoding, 64\,B packing, and CVT storage.}
    \Description{Bar chart of net physical-memory demand as a percentage of native size for four models. BF16 values cluster near 71 percent; mixed-precision values range from 84.4 to 88.2 percent.}
\label{fig:net-mdr}
\end{figure}

\textbf{Result.} Figure~\ref{fig:net-mdr} reports the net memory demand, including recoded payloads, alignment waste due to 64\,B packing, and the Chunk Vector Table (CVT). Including all these costs, the BF16 configurations of Gemma2, Llama3.1, Qwen3, and DSv2 occupy only 70.9--71.2\% of their native footprint, while their mixed-precision configurations with FP8 occupy 84.4--88.2\%. Cache-line packing and the CVT add 0.91--1.09 percentage points of native footprint across all configurations. Thus, profiled mappings and system overheads preserve nearly all the raw recoding benefit.

\textbf{Layout and metadata accounting.} Table~\ref{tab:metadata} presents the relative and absolute metadata sizes across virtual page sizes. The CVT stores one bit per 64\,B line and thus costs 0.195\%, independent of page size. For 4\,KB chunks, cache-line packing adds 0.82\% for the representative Llama3.1 configuration, yielding a total overhead of 1.02\% of native data size. This accounting uses the 64-bit PPTE described in Section~\ref{sec:ppt}, replacing an equally sized conventional last-level PTE. The RDT and per-stream control state are reported separately. Chunk-sized input/output buffers, allocator fragmentation, and any additional implementation-specific protection or translation metadata are not included in the 1.02\% figure.

\begin{table}[b]
\caption{Accounted layout and metadata overhead versus virtual-page size. Percentages are relative to native data size; the representative packing value is for Llama3.1 at 32K context. Chunks remain 4\,KB. }
\label{tab:metadata}
\centering
\small
\setlength{\tabcolsep}{2.4pt}
\renewcommand{\arraystretch}{0.96}

\begin{tabular}{@{}lrrr@{}}
\toprule
\textbf{Structure} & \textbf{4\,KB} & \textbf{64\,KB} & \textbf{2\,MB} \\
\midrule
\multicolumn{4}{@{}l}{\textit{DRAM cost (\% of native data)}} \\
64\,B packing$^a$          & 0.820   & 0.820   & 0.820 \\
CVT (1\,b/64\,B line)     & 0.195   & 0.195   & 0.195 \\
\cmidrule(lr){1-4}
\textbf{Accounted layout + metadata}
                           & \textbf{1.02} & \textbf{1.02} & \textbf{1.02} \\
Net BF16 demand$^b$        & 71.0    & 71.0    & 71.0 \\
\midrule
\multicolumn{4}{@{}l}{\textit{CVT storage for $N$ native bytes}} \\
CVT                        & $N/512$ & $N/512$ & $N/512$ \\
\midrule
\multicolumn{4}{@{}l}{\textit{On-chip state (page-size independent)}} \\
RDT & \multicolumn{3}{c}{$\leq$1\,KB (143 entries $\times$ 7\,B)} \\
Decoder stream state
    & \multicolumn{3}{c}{$\sim$16\,B per active stream} \\
\bottomrule
\end{tabular}

\vspace{1pt}
\parbox{\linewidth}{\scriptsize
$^a$Representative value; measured packing ranges from 28--36\,B per recoded
4\,KB chunk across configurations. Because the chunk remains 4\,KB, this term
is independent of page size.
$^b$Representative Llama3.1 value; Figure~\ref{fig:net-mdr} reports exact
model-level results. Chunk buffers, allocator fragmentation, and additional implementation-specific translation/protection state are excluded; the 64-bit PPTE replaces a conventional entry.}
\end{table}

Larger pages reduce PPT overheads 
but do not reduce the CVT or packing costs, which are determined by cache lines
and recoding chunks. Thus, the CVT and packing costs do not require a special virtual-page size; the complete translation and allocation implementation must still account for its own metadata and fragmentation.

\begin{figure*}[t]
    \centering
    \includegraphics[width=0.9\linewidth]
        {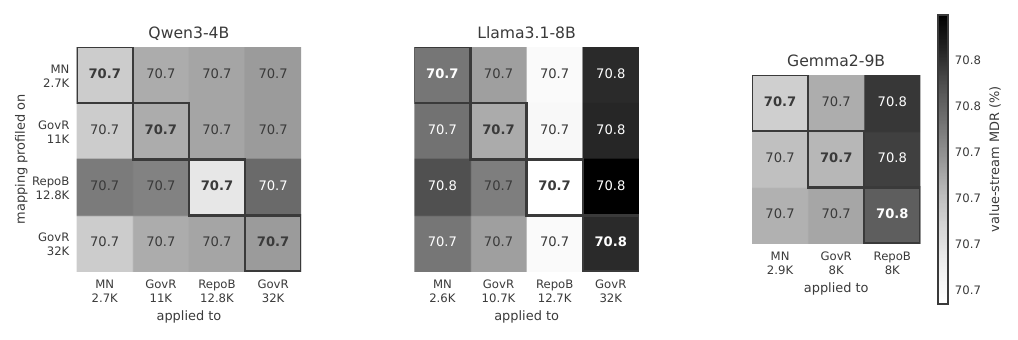}
    \caption{KV-cache size factor achieved from cross-prompt mappings.}
    \Description{Three heatmaps compare KV compression with mappings transferred between prompts for Qwen3, Llama3.1, and Gemma2. The small variation supports the reported transfer result within this set.}
\label{fig:xprompt-confusion}
\end{figure*}

\textbf{Mappings transfer across the evaluated prompts.} Figure~\ref{fig:xprompt-confusion} profiles per-layer KV-cache top-7 mappings on one workload and applies them to another, over all ordered pairs of LongBench's~\cite{bai2024longbench} MultiNews, GovReport, and RepoBench-P (plus a true 32{,}768-token GovReport document for Qwen3 and Llama3.1). Whether applied to the profiling prompt or an unrelated one---different domain, length, and up to a $12\times$ context length---the value-stream MDR changes by at most 0.06 percentage points across all 41 cells and three architectures. These results support profiling per-layer dictionaries offline and shipping them with the model as static \texttt{metaID}s for the evaluated workloads. They do not establish prompt independence for all inputs or after fine-tuning; an unfavorable distribution remains lossless through outlier handling and native fallback, but can reduce compression.

\textbf{Shared metadata and fallback.} The RDT shares exponent mappings across many parcels: 26 dictionaries cover all 3.9 million Llama3.1 weight parcels. The largest evaluated configuration, Qwen3 mixed precision including KV mappings, requires only 143 seven-byte entries, or 1001\,B. Each active decoder stream maintains only about 16\,B of cursor and mapping state.

Recoding falls back to the native chunk when it cannot save at least one cache line. Fallbacks occur in fewer than one in $10^5$ BF16 weight chunks, 0.02--0.48\% of FP8 weight chunks, and at most 0.003\% of KV chunks. Footprint is also stable across chunk sizes from 512\,B to 4\,KB: even a per-chunk oracle improves the 512\,B result by at most 0.2 percentage points. Thus, chunk size can be selected for decoder parallelism and restart granularity rather than recoding effectiveness. Offline weight recoding takes 24--110 minutes using 16 Intel Xeon threads.

\textbf{Comparison with lossless encodings.} The native baseline stores and transfers the original FP8 or BF16 values; all comparisons preserve every bit. For weights, B$\Delta$I~\cite{BDI} retains 99.9\% of native traffic because repeated exponents do not make adjacent floating-point words similar: their sign and mantissa bits still differ. ZipNN~\cite{zipnn} reduces the BF16 weight representation to 66.2\%, close to the 65.0\% entropy bound, while DFloat11~\cite{dfloat11} reports approximately 70\%. Our BF16 footprint including packing and CVT storage is approximately 71\%. These representation sizes motivate a tradeoff between compression and decode organization; they are not a controlled end-to-end performance comparison. ZipNN and DFloat11 use variable-length Huffman codes, while our fixed 3-bit BF16 exponent codes simplify independently restartable chunk decoding and support KV values generated during inference. Parallel decoding is not unique to fixed-width codes; the relevant distinction is the hardware and metadata needed to sustain it.

More importantly, the PPT, CVT, and shared RDT make this encoding a virtual-memory representation in which recoded and native chunks can coexist while the xPU receives the original FP8 or BF16 values. Our design changes the storage and loading of model weights and KV-cache, but not LLM kernels, arithmetic, or numerical values.

\textbf{Capacity consequence.} For concurrent sequences, weights are shared, so the capacity-limited residency is $B_{\max}=\lfloor(M_{\mathrm{avail}}-W)/K\rfloor$, where $W$ is the model footprint, $K$ the per-sequence KV footprint, and $M_{\mathrm{avail}}$ is available system memory after reserving runtime storage. Reducing both $W$ and $K$ can increase resident sequence count. This is a capacity relationship, not a measured serving-throughput result; runtime buffers, allocator behavior, and scheduling constrain realized concurrency.

\textbf{Methodology.} The four models are Gemma2-9B, Llama3.1-8B, Qwen3-4B, and DeepSeek-Coder-V2-Lite (DSv2; 16B, MLA+MoE). Each is evaluated in all-BF16 and mixed-precision configurations. In the latter, attention and MLP tensors use FP8, while normalization, embedding, and head tensors and all KV-caches remain BF16. These models span dense grouped-query attention, sliding-window attention (21 of Gemma2's 42 layers use a 4096-token window), and latent attention with sparse experts (6 of DSv2's 64 experts are active).

We obtain weights from model checkpoints and capture KV-caches for LongBench MultiNews, GovReport, and RepoBench-P prompts of 2.7K--12.8K tokens, plus one GovReport prompt truncated to 32,768 tokens, each followed by 128 greedy decode steps. For each profiled mapping scope, we compute the exact size of every recoded 4\,KB weight parcel and KV chunk after 64\,B packing and add the CVT cost. Normalized footprints are \emph{parcel/native}; factors use full-precision byte counts even when absolute sizes are rounded for display.

\subsection{Simulated DRAM Traffic, Service Time, and Energy}
\label{sec:eval-dram}

\textbf{Result.}
In serialized replay, page parcels reduce BF16 traffic by 24.7--28.7\% per decode step, with
proportional reductions in simulated DRAM service time and modeled energy. Table~\ref{tab:dram-results} reports the results for two
representative layers under HBM3 and DDR5 simulation configurations.

\begin{table}[t]
\centering
\small
\setlength{\tabcolsep}{2.2pt}
\caption{BF16 traffic per decode step over the two-layer replay and
Ramulator~2.0 drain-cycle factors. Factors are recoded/native, computed from
unrounded counts. Cycle factors agree on HBM3 and DDR5 to the shown precision.}
\label{tab:dram-results}
\begin{tabular}{llrrrr}
\toprule
& & \multicolumn{2}{c}{Traffic (GB/step)} & \multicolumn{2}{c}{Factor} \\
\cmidrule(lr){3-4}\cmidrule(lr){5-6}
Model & Ctx & Native & Parcel & Traffic & Cycles \\
\midrule
Qwen3-4B
  & 2.7K & 0.43 & 0.31 & 0.723 & 0.723 \\
  & 32K  & 0.67 & 0.51 & 0.753 & 0.754 \\
Llama3.1-8B
  & 8K   & 0.94 & 0.68 & 0.721 & 0.721 \\
  & 32K  & 1.14 & 0.83 & 0.724 & 0.724 \\
Gemma2-9B
  & 2.9K & 0.84 & 0.60 & 0.713 & 0.713 \\
  & 8K   & 0.89 & 0.64 & 0.713 & 0.714 \\
\bottomrule
\end{tabular}
\end{table}

\begin{figure}[t]
    \centering
    \includegraphics[width=0.78\linewidth]{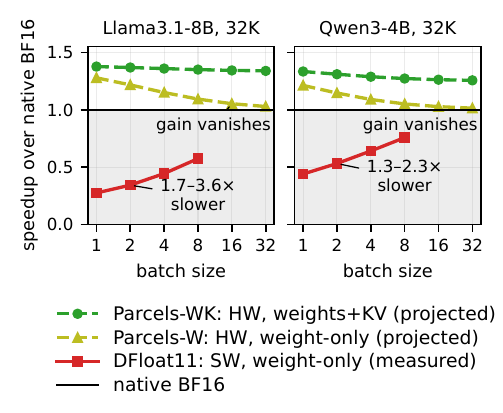}
    \caption{\textbf{KV coverage and decompression cost determine the
    inference benefit.} Speedup over native BF16 at 32K context. Parcels-W
    (weights only) and Parcels-WK (weights and KV) curves are approximate bandwidth-bound
    ceilings calculated from traffic. Software baseline, DFloat11, is
    measured on an A100-80GB against matched native execution
    (Section~\ref{sec:eval-performance}).}
    \Description{Two panels compare batch-size trends at 32K context for Llama3.1 and Qwen3. Parcel curves are traffic-based ceilings; DFloat11 points are software measurements against a matched native baseline.}
\label{fig:final}
\end{figure}

\textbf{Comparison with baseline.}
DFloat11~\cite{dfloat11} compresses weights but leaves the KV-cache unchanged. Weight-only
savings shrink as batch size and context grow: weights are shared across
sequences, while each sequence adds its own KV traffic. We isolate this
limitation using \emph{Parcels-W}, a weight-only version of our design.
For Llama3.1 at 32K, its traffic savings fall from 22\% at batch 1 to 8\%
at batch 8 and 5\% at batch 16. The full design, \emph{Parcels-WK}, maintains
27\%, 26\%, and 25\%, respectively. Figure~\ref{fig:final} shows the
corresponding bandwidth-bound speedup ceilings. Within this traffic model, recoding KV values therefore
preserves the benefit as batch size and context grow. This ablation isolates the contribution of KV coverage within the Page Parcels organization.

\textbf{Why it works.}
In these schedules, the packed layout transfers fewer bytes while preserving row locality. Under serialized replay, the cycle factor tracks the traffic factor within 0.05 percentage points, while row-buffer hit rates remain unchanged (0.968 on HBM3 and 0.983 on DDR5). The advantage persists with up to 16 interleaved streams; occupying fewer rows can reduce row conflicts. Fewer transfers and row activations also reduce modeled DRAM energy: Llama3.1 at 32K falls from 36.8 to 26.6\,mJ per step for the replayed layers.

\textbf{Methodology.}
We derive access schedules from exact parcel sizes and replay them in Ramulator~2.0~\cite{ramulator2.0} using 64\,B transactions. Gemma2's sliding-window layers read at most 4096 KV rows. We test serialized and up to 16 interleaved streams at 512\,B--4\,KB granularities. Traffic and cycle factors are \emph{parcel/native}, computed from unrounded counts. Energy assumes 4.0\,pJ per transferred bit and 1.0\,nJ per row activation, excluding codec hardware. For each batch, we combine shared weight and per-sequence KV traffic. The parcel curves in Figure~\ref{fig:final} show native/parcel traffic as an approximate bandwidth-bound speedup ceiling. Table~\ref{tab:dram-results} reports factors from unrounded counts.

The schedules are derived from tensor access requirements and parcel sizes, rather than recorded transactions from an executing parcel-aware GPU. Drain cycles therefore quantify the memory subsystem under the replay's issue order and concurrency. These results do not establish the costs of a complete GPU execution model, codec backpressure, translation-cache misses, or operating-system allocation activity. Likewise, close agreement between traffic and drain-cycle ratios is evidence about the replayed streaming accesses, not an independent validation of end-to-end inference speedup. The HBM3/DDR5 replays and the A100 timing calibration answer different questions and are not treated as the same hardware configuration.

\subsection{Projected Decode Performance}
\label{sec:eval-performance}

\textbf{Result.}
A roofline model calibrated to native A100 execution projects 1.38--1.40$\times$ decode speedup for Llama3.1, 1.26--1.31$\times$ for Qwen3, and 1.31--1.37$\times$ for Gemma2, assuming the memory-path decoder keeps pace with DRAM.

\textbf{Comparison with baseline.}
The baseline DFloat11~\cite{dfloat11} decompresses each block's weights on the GPU before execution. This adds an almost fixed 56.5\,ms per decode step for Llama3.1 and 25.7\,ms for Qwen3. At 32K context, measured decode execution therefore takes 1.7--3.6$\times$ as long as matched native BF16 for Llama3.1 and 1.3--2.3$\times$ for Qwen3 (Figure~\ref{fig:final}). The smaller weight footprint saves capacity, but decompression makes execution slower.

\textbf{Why it works.}
Page parcels reconstruct values on the memory path, avoiding separate GPU decompression. Independent chunks enable parallel reconstruction. In the calibrated model, Llama3.1 is bandwidth-bound across the evaluated configurations, so reducing traffic produces nearly proportional projected latency savings. The modeled compute component for Qwen3 and Gemma2 limits their projected speedup.

\textbf{Methodology.}
We measure native inter-token time with vLLM~\cite{vllm} on A100 GPUs at batch sizes 1--16 and contexts 2K--32K. The roofline model accounts for sliding-window and MLA/MoE traffic. Mean calibration error is 3.7\% for Llama3.1, 3.7\% for Qwen3, and 4.4\% for Gemma2. We require at most 10\% mean calibration error to report a projected speedup; DSv2's 14.7\% error excludes it from latency projections. The calibration errors describe agreement with native execution, not uncertainty bounds on compressed execution. In particular, calibration does not validate the added memory path or show that it can sustain the required throughput. We do not project prefill gains because prefill is compute-bound in these experiments.

We evaluate DFloat11~0.5.0 and matched native BF16 models with
Transformers~5.16 ~\cite{transformers} on the same A100-80GB. Both use identical token sequences,
SDPA~\cite{attention-transformer} attention, chunked prefill, eight warm-up steps, and 128 greedy decode
steps. We profile GPU kernel time over eight additional steps and normalize
to native BF16 in the same harness. Thus, DFloat11 results are measured
against its matched Transformers baseline; parcel latency results are
projections calibrated to native vLLM. The parcel curves in
Figure~\ref{fig:final} show traffic-based ceilings. The figure consequently juxtaposes two kinds of evidence, with different matched software baselines; it does not measure a head-to-head Page Parcels versus DFloat11 speedup.

\subsection{Sensitivity and Limits of the Evaluation}
\label{sec:eval-limits}

\textbf{When traffic savings become latency savings.}
Let $D_0$ be native bytes transferred per decode step, $rD_0$ the recoded bytes, $B$ the sustained physical-memory bandwidth, and $Q$ the decoder's throughput in reconstructed native bytes per second. Even for a fully streaming access, the time spent moving and reconstructing data is bounded below by
\begin{equation}
  T_{\mathrm{data}} \geq
  \max\!\left(\frac{rD_0}{B},\frac{D_0}{Q}\right).
  \label{eq:codec-throughput-bound}
\end{equation}
Consequently, reaching the traffic-only ceiling requires $Q\geq B/r$, as well as sufficient compute throughput and overlap. A decoder merely matching $B$ in reconstructed bytes per second would cap the effective-bandwidth gain. Metadata fetches, chunk start-up, partial accesses, and recoder stalls can further increase latency. Equation~\ref{eq:codec-throughput-bound} expresses a provisioning requirement; it is not a measured codec result.

An additive sensitivity bound makes the remaining timing budget explicit. If $S_{\mathrm{ideal}}$ is a reported roofline speedup and $\Delta$ is the additional unhidden latency omitted from that projection, then
\begin{equation}
 S_{\mathrm{real}} =
 \frac{1}{1/S_{\mathrm{ideal}}+\Delta/T_{\mathrm{native}}}.
 \label{eq:overhead-sensitivity}
\end{equation}
Under this sensitivity model, a net speedup requires
$\Delta/T_{\mathrm{native}}<1-1/S_{\mathrm{ideal}}$.
For the projected range of 1.26--1.40$\times$, the corresponding break-even budget is 20.6--28.6\% of native latency; an implementation needs less overhead to retain a substantial fraction of the projected gain. These percentages are algebraic consequences of the projections, not additional experiments. They show why a bandwidth calculation alone cannot establish realized performance.

\textbf{Architectural validation still required.}
The reported footprint and traffic results support compact storage of the evaluated weights and KV values. They do not establish codec area, frequency, power, or sustained bandwidth. The per-stream state in Table~\ref{tab:metadata} excludes chunk-sized buffers and does not determine total hardware cost. RTL synthesis and a cycle-accurate or prototype implementation would be needed to measure those costs, including outlier handling, partial-chunk buffering, and online KV writeback. DRAM energy estimates exclude codec and SRAM energy, so the evaluation does not establish a net system-energy reduction.

The proposed translation and allocation path also requires evaluation under metadata-cache misses, nonsequential accesses, cross-frame parcels, concurrent allocation and reclamation, and partially filled KV chunks. Two-layer replay cannot capture all layer-to-layer interactions, cache effects, or application scheduling.

\textbf{Scope of the LCP comparison.} Section~\ref{sec:lcp-comparison} compares the addressing, outlier handling, and placement mechanisms of LCP and Page Parcels. The quantitative evaluation uses native and weight-only baselines. Measuring the performance contribution of the layout itself requires an LCP comparison with the exponent codec, tensor traces, memory geometry, metadata budget, and decoder resources held fixed; that controlled comparison remains future work. The B$\Delta$I result characterizes that codec and is not used as a proxy for LCP.

\textbf{Scope of generality.}
Our data evidence covers four model families, two floating-point configurations, and the specified prompt set. The architecture separates parcel addressing from exponent recoding, but all quantitative results use this codec and streaming inference accesses. Other codecs, formats, fine-tuned models, or access patterns may change compression, fallback frequency, and the balance between compute and memory time. At the codec level, native fallback preserves information when compression is ineffective; it does not guarantee a performance benefit. Broader generality and measured end-to-end acceleration therefore remain claims to test, rather than conclusions of the present evaluation.

\section{Related Work and Scope of the Contribution}
\label{sec:related}

\subsection{Lossless LLM Representations and Execution}

Prior lossless LLM representations exploit the low entropy of floating-point exponents. ZipNN~\cite{zipnn} targets lossless model storage and transfer. NeuZip~\cite{neuzip} compresses exponents using asymmetric numeral systems and reconstructs weight matrices during execution; its additional mantissa truncation is a separate, lossy option. DFloat11~\cite{dfloat11} uses variable-length entropy coding and GPU decompression for BF16 weights. These approaches establish that separating floating-point fields and exploiting exponent skew can save memory without changing the represented values.

ZipServ~\cite{zipserv} is a particularly close encoding and execution comparison: its fixed-length representation enables parallel decoding, and its fused decompression--GEMM kernel avoids intermediate weight materialization. Its published design targets weights and identifies KV-cache compression as future work. More recently, Tan et al.~\cite{tan2026shannon} align ANS decompression with GEMM tiles and integrate it into an inference runtime. Page Parcels place recoding and reconstruction on a dedicated memory path and combine weight and KV storage with parcel translation. This approach uses memory-system and allocation support to supply native values to compute kernels, while these software approaches integrate decompression into GPU execution.

For KV data, Heilper and Singer~\cite{heilper2025lossless} study BF16 and FP8 KV tensors, including static Huffman dictionaries trained on representative data. We build on that opportunity by specifying independently decodable chunks, native-chunk fallback, shared dictionary selection, and physical placement for KV values produced during inference. These mechanisms connect the compressed representation to online allocation, storage, and access.

\subsection{Hardware Support and Numerical Fidelity}

Huff-LLM~\cite{huffllm} retains losslessly compressed weights across storage, main memory, and on-chip buffers, demonstrating that lossless LLM compression is also an architectural concern. Page Parcels focus on the virtual-to-physical organization of both static weights and dynamically produced KV data. Ecco~\cite{ecco} combines nonuniform quantization with entropy-aware cache compression and parallel hardware decoding. Its approximation and cache organization address a different numerical contract from preserving every original BF16 or FP8 bit. Similarly, block-scaled formats such as MXFP4 and NVFP4~\cite{mxfp4,nvfp4} change the representation's numerical precision. Our savings are relative to the supplied BF16 or FP8 tensors; lossless storage does not recover information already removed by any earlier quantization.

\subsection{What Page Parcels Change Relative to LCP}
\label{sec:lcp-comparison}

Page Parcels organize LLM data as variable-length, independently decodable multi-line chunks, whereas Linearly Compressed Pages (LCP)~\cite{lcp} assigns cache lines to compressed slots of a common size within each page. Both preserve a conventional virtual-page abstraction and use compact physical storage to reduce memory demand. LCP accommodates adapted compression algorithms; our comparison distinguishes its line-slot organization from the chunk organization and exponent codec instantiated here. Their principal differences concern the unit of reconstruction, location metadata, fallback policy, and physical placement (Table~\ref{tab:lcp-comparison}).

\begin{table}[t]
\caption{Architectural differences between LCP~\cite{lcp} and Page Parcels.}
\label{tab:lcp-comparison}
\small
\renewcommand{\arraystretch}{1.12}
\begin{tabularx}{\linewidth}{@{}>{\raggedright\arraybackslash}p{0.18\linewidth}YY@{}}
\toprule
Aspect & LCP & Page Parcels \\
\midrule
Reconstruction unit & Cache line in a common-size compressed slot & Independently decoded multi-line chunk of variable physical length \\
Location & Linear slot offset; metadata for exceptions & PPT for parcel location; CV indexing for chunk boundaries \\
Storage fallback & Full cache line in exception storage & Native chunk stored alongside recoded chunks \\
Physical placement & Supported compressed-page size classes & Cache-line-aligned parcels packed across frame boundaries \\
Codec metadata & Per-page compression type and line-exception metadata & Shared exponent dictionaries in the RDT and per-page chunk vectors \\
Data lifetime & General memory accesses and changing line compressibility & Immutable weights and write-once KV chunks followed by streaming reads \\
\bottomrule
\end{tabularx}
\end{table}

\textbf{Chunk granularity and indexed reconstruction.}
LCP's linear slot addressing provides a direct location for each compressed cache line. Page Parcels pool recoding savings over several lines and use the CV to identify each chunk's actual physical extent. A chunk can therefore occupy a different number of lines from its neighbors while remaining independently decodable. The decoder locates the requested chunk without reconstructing preceding chunks, allowing multiple chunks to be processed in parallel. For LLM streams, this organization couples sequential transfers with independent reconstruction units; the corresponding costs are CV lookup and chunk buffering.

\textbf{Value outliers and storage fallback.}
LCP's placement exceptions are complete cache lines. The Page Parcels exponent codec distinguishes value-level exponent outliers from chunk-level fallback: a rare exponent extends the chunk's outlier list, while the sign and mantissa remain in their regular arrays. The chunk retains its native representation only when recoding cannot save a cache line. This distinction lets a chunk retain the savings from frequent exponents while representing rare values exactly, matching the skewed distributions characterized in \S\ref{sec:ValDist}.

\textbf{Packing and data lifetime.}
LCP allocates compressed pages from supported size classes. Page Parcels use cache-line-aligned extents that can cross physical-frame boundaries, retaining fine-grained differences in chunk sizes as physical capacity savings. The PPT locates these extents while preserving fixed-size virtual pages. LCP also handles writes that change line compressibility; Page Parcels use immutable weights and write-once KV chunks to keep their packed extents stable after creation. Shared RDT entries amortize exponent mappings across pages and provide profiled mappings for online KV recoding. Together, these choices adapt the storage organization to long, repeated reads of model data and incrementally produced KV streams.

FlatPack~\cite{flatpack} uses block fragmentation and shared expansion space to reduce reorganization costs when compressed sizes change. Its focus on mutable compressed memory complements the lifetime assumptions of Page Parcels, whose contiguous packing and reconstruction path target weights and newly generated KV chunks.

\subsection{Specialization and Reuse}

The evaluated codec targets BF16 and FP8 exponent distributions. The PPT and CVT describe chunk locations and extents, while the RDT supplies codec metadata. Other independently decodable codecs could reuse this organization subject to the size and alignment constraints in \S\ref{sec:codec-interface}. Supporting additional codecs or update patterns requires corresponding codec logic and storage-management support.

\section{Conclusions}

Page Parcels organizes losslessly recoded LLM weights and KV data as variable-size, independently decodable chunks. Where LCP uses fixed-size compressed cache-line slots and full-line exceptions, Page Parcels combines chunk-vector indexing with cache-line-aligned packing across physical frames. Its FP8/BF16 codec handles exponent outliers within each chunk, while shared dictionaries support both offline weight recoding and online KV recoding. Together, these mechanisms support streaming access to read-only weights and write-once KV chunks while reconstructing the original floating-point bit patterns.

Checkpoint and captured-KV analysis yields BF16 footprints of 70.9--71.2\% of native size after the accounted packing and metadata costs. Two-layer replay reports 24.7--28.7\% lower BF16 traffic and corresponding reductions in modeled DRAM service time and energy. Native-execution-calibrated roofline projections indicate potential decode speedups of 1.26--1.40$\times$ for three models when the recoded-data path sustains memory bandwidth. These results quantify the storage and streaming-traffic benefits of the FP8/BF16 organization.

Future work will connect these savings to realized performance and hardware cost through codec synthesis and full-system evaluation of translation, buffering, allocation, and KV writes.

\begin{acks}
ChatGPT was used to assist with manuscript editing and formatting. The authors are responsible for the technical content and verification of all results and references.
\end{acks}

\bibliographystyle{ACM-Reference-Format}
\bibliography{ref,new_related_refs}
\end{document}